\documentclass[10pt]{wlscirep}

\usepackage{xcolor}
\usepackage{lineno}
\usepackage{bm}
\usepackage[cal=pxtx]{mathalpha}

\title{Nuclear-Magnetic Interference Identifies Altermagnets and Electronic Band Symmetry}

\author[1,2,+]{Sijie Xu}
\author[3,+]{Xizhi Fu}
\author[1,2]{Yuan Fang}
\author[4]{Navid Qureshi}
\author[1,2]{Han Wang}
\author[1,2]{Zehao Wang}
\author[1,2,5]{Tingjun Zhang}
\author[6]{Yan Wu}
\author[6]{Masaaki Matsuda}
\author[7]{Chenyang Jiang}
\author[1,2]{Qimiao Si}
\author[3,8,*]{Junwei Liu}
\author[1,2,*]{Pengcheng Dai}
\author[1,2,*]{Tong Chen}

\affil[1]{Department of Physics and Astronomy, Rice University, Houston, Texas, USA}
\affil[2]{Rice Laboratory for Emergent Magnetic Materials and Smalley-Curl Institute, Rice University, Houston, Texas, USA}
\affil[3]{Department of Physics, Hong Kong University of Science and Technology, Hong Kong SAR, China}
\affil[4]{Institut Laue-Langevin, Grenoble, France}
\affil[5]{Applied Physics Graduate Program, Smalley-Curl Institute, Rice University, Houston, Texas, USA}
\affil[6]{Neutron Scattering Division, Oak Ridge National Laboratory, Oak Ridge, Tennessee, USA}
\affil[7]{Neutron Technologies Division, Oak Ridge National Laboratory, Oak Ridge, Tennessee, USA}
\affil[8]{IAS Center for Quantum Matter, Hong Kong University of Science and Technology, Hong Kong SAR, China}

\affil[*]{liuj@ust.hk; pdai@rice.edu; tc39@rice.edu}
\affil[+]{These authors contributed equally to this work}

\begin{abstract}
Altermagnets are compensated collinear magnets whose opposite-spin sublattices are related by crystal rotation or mirror rather than by inversion or translation, giving rise to a characteristic spin-momentum-locking pattern in electronic bands with symmetry-enforced nodal planes. Identifying altermagnetism experimentally has relied on material-specific signatures, and the symmetry of the band splitting has been resolved mainly by photoemission spectroscopy, which probes electronic states near the surface. Here we establish the nuclear-magnetic interference (NMI), which encodes the relative phase between the nuclear and magnetic structure factors, as a general bulk probe for identifying altermagnets and determining the symmetry of their spin splitting. On a domain-engineered single crystal of altermagnetic $\alpha$-MnTe (95-97\% single-domain population), spherical neutron polarimetry determines the complete complex NMI, which is purely real, a phase forbidden in conventional antiferromagnets that are symmetric under translation or inversion combined with time reversal. Half-polarized neutron diffraction at 125 Bragg reflections maps the projected NMI in three dimensions. Because the NMI and the nonrelativistic spin splitting obey the same sublattice-exchange symmetry, the nodal planes of the map contain every symmetry-enforced spin-degenerate plane of the electronic bands, a correspondence that calculations confirm for four further altermagnets, metallic and insulating.
\end{abstract}
\begin{document}

\flushbottom
\maketitle

\thispagestyle{empty}

\section*{Introduction}\label{sec1}

\begin{figure}[h]
\centering
\includegraphics[width=1\textwidth]{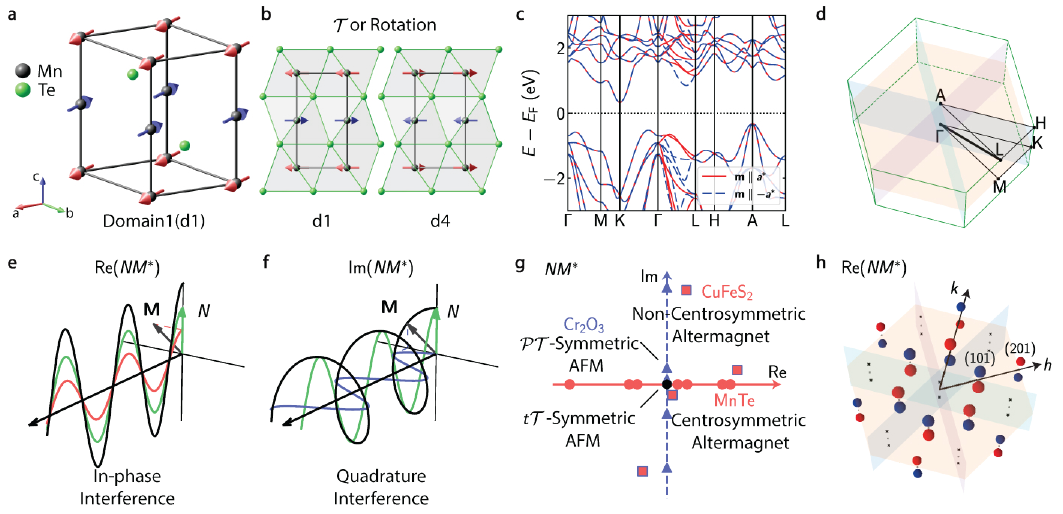}
\caption{\textbf{Nuclear-magnetic interference (NMI) mirrors the band structure symmetry of altermagnets.} \textbf{a}, Crystal and magnetic structure of $\alpha$-MnTe in domain d1 generated with Mag2Pol software~\cite{qureshi2019mag2pol}. Moments are along $\mathbf{a}^*$. \textbf{b}, Side view of the time-reversed domains d1 and d4. \textbf{c}, Band structure of $\alpha$-MnTe calculated without spin-orbit coupling for the two spin channels. \textbf{d}, Brillouin zone and high-symmetry path. Shaded planes are the spin-degenerate nodal planes. \textbf{e,f}, Schematics of in-phase and quadrature interference between the nuclear and magnetic amplitudes, corresponding to $\mathrm{Re}(NM^*)$ and $\mathrm{Im}(NM^*)$. \textbf{g}, Scaled $NM^*$ at selected Bragg reflections in the complex plane for compensated collinear magnets: $t\mathcal{T}$-symmetric AFMs at the origin, $\mathcal{PT}$-symmetric AFMs on the imaginary axis, centrosymmetric altermagnets are on the real axis, and non-centrosymmetric altermagnets off both axes. \textbf{h}, Calculated NMI map $\mathrm{Re}(NM^*)$ of $\alpha$-MnTe (domain d1) at Bragg positions in reciprocal space. Sphere size is proportional to the square root of magnitude and color indicates the sign (red, positive; blue, negative).
}\label{fig1}
\end{figure}

In a conventional collinear antiferromagnet (AFM), the two opposite-spin sublattices are related by a translation $t$ or by inversion $\mathcal{P}$. Combined with time reversal $\mathcal{T}$, either operation leaves the magnetic state invariant and enforces spin degeneracy of the electronic bands in the nonrelativistic limit. In altermagnets, by contrast, moments compensate exactly in real space, but opposite-spin sublattices are related only through a rotation or mirror~\cite{vsmejkal2020crystal, vsmejkal2022beyond, vsmejkal2022emerging, liu2022spin, mazin2021prediction, song2025altermagnets, jungwirth2026symmetry} (Figs.~\ref{fig1}a,b). The result is spin-momentum locking of electronic bands~\cite{ma2021multifunctional,hu2025catalog,xu2026chemical}, whose spin splitting alternates in sign across reciprocal space and vanishes on symmetry-enforced nodal planes~\cite{hayami2019momentum, yuan2020giant} (Figs.~\ref{fig1}c,d). These nodes reflect the underlying symmetry, which shapes anisotropic spin-polarized transport~\cite{naka2019spin, gonzalez2021efficient, shao2021spin} and enables distinctive spintronic functionalities in altermagnets \cite{han2024electrical, zhou2025manipulation, fu2026unified}. 

Experiments have established characteristic electronic bands~\cite{krempasky2024altermagnetic, osumi2024observation, fedchenko2024observation, lee2024broken, reimers2024direct, yang2025three, jiang2025metallic}, magnetic scattering~\cite{hariki2024x, liu2024chiral,biniskos2025systematic,sun2025observation,sears2026altermagnetic,faure2026altermagnetism, jost2026chiral, liu2026observation1,smith2026controlled,misawa2026electric}, and magnetic domain responses~\cite{amin2024nanoscale} in several candidate altermagnets, most extensively in $\alpha$-MnTe and CrSb. Each of these routes, however, is specific to a material or a probe. Angle-resolved photoemission spectroscopy (ARPES) measures the electronic bands directly~\cite{krempasky2024altermagnetic, osumi2024observation, fedchenko2024observation, lee2024broken, reimers2024direct, yang2025three, jiang2025metallic}, but it samples the surface and the occupied states, works best on conducting samples, and produces spectra complicated by finite resolution, domain averaging and spin-orbit coupling. Transport~\cite{gonzalez2023spontaneous, liu2026strain}, X-ray and neutron scattering~\cite{hariki2024x, liu2024chiral,biniskos2025systematic,sun2025observation,sears2026altermagnetic,faure2026altermagnetism, jost2026chiral, liu2026observation1,smith2026controlled,misawa2026electric}, and other measurements~\cite{amin2024nanoscale} are sensitive to altermagnetism, but each relies on material-specific signatures whose interpretation requires an independently characterized magnetic structure. For RuO$_2$ and bulk KV$_2$Se$_2$O, characterizations of the magnetic structure have reached conclusions~\cite{kessler2024absence, hiraishi2024nonmagnetic, sun2025antiferromagnetic} that conflict with early proposals~\cite{berlijn2017itinerant, bose2022tilted, feng2022anomalous, karube2022observation}. What is missing is a bulk probe of an observable that obeys the symmetry of the altermagnetic order itself, so that a single measurement both identifies the order and determines the symmetry of the band splitting.

Polarized neutron diffraction provides such an observable. At a Bragg reflection where nuclear and magnetic scattering coincide, the magnetic structure factor $M$ differs from the nuclear one $N$ by a complex factor $M = CN$. The unpolarized intensity $|N|^2 + |\mathbf{M}_\perp|^2$ depends on $C$ only through $|C|$; the phase of $C$, which records where the magnetic sublattices sit relative to the nuclear scatterers, is averaged out. Polarized neutrons recover it through the nuclear-magnetic interference (NMI) $NM^*=C^*|N|^2$, because its real and imaginary parts act differently on the neutron spin~\cite{chatterji2005neutron, boothroyd2020principles}. The real part makes the scattering spin dependent, polarizing the scattered beam and giving different Bragg intensities for two incident spin states (Fig.~\ref{fig1}e), whereas the imaginary part rotates the polarization (Fig.~\ref{fig1}f). In an altermagnet, the nonmagnetic ligands that distinguish the two sublattices supply the nuclear amplitude. This amplitude acts as a reference wave, much as in holography, and makes the phase of the magnetic amplitude measurable. Because this phase is fixed by the symmetry that relates the spin sublattices, the position of $NM^*$ in the complex plane classifies compensated collinear magnets (Fig.~\ref{fig1}g).

The spin-dependent intensity was observed more than half a century ago, long before altermagnetism was recognized. Half-polarized neutron diffraction (HPND) on field-cooled $\mathrm{MnF_2}$ found $I_z^+ \neq I_z^-$, where $I_z^+$ and $I_z^-$ denote observed Bragg intensities for incident neutrons polarized parallel ($+$) or antiparallel ($-$) to the $z$ direction normal to the scattering plane, respectively~\cite{alperin1962polarized}. Theory now links the real part of the NMI, which is proportional to $I_z^+ - I_z^-$, to altermagnetism~\cite{mcclarty2025observing}, and recent HPND measurements have revisited the effect in partially domain-imbalanced crystals of $\alpha$-MnTe~\cite{liu2026observation}. These studies show that the NMI can be observed in a crystal with domain imbalance and connect it to altermagnetism, but issues remain in using the NMI to separate altermagnets from conventional AFMs~\cite{song2025altermagnets, jungwirth2026symmetry}. First, in a mixed-domain crystal the interference is scaled by the domain imbalance, which must be determined independently. Second, HPND records only one projection of the real part, so the complete complex phase that separates altermagnets from conventional AFMs is not measured. Third, how the NMI varies across reciprocal space, and what that variation reveals about the electronic bands, has not been addressed.

Here we establish the NMI as an almost universal fingerprint of altermagnetism and as a readout of the symmetry of electronic band splitting, and we demonstrate a measurement standard on $\alpha$-MnTe (Fig.~\ref{fig1}a-d), whose altermagnetism has been established~\cite{krempasky2024altermagnetic, osumi2024observation, lee2024broken, amin2024nanoscale, gonzalez2023spontaneous, liu2026strain, hariki2024x, jost2026chiral}. By symmetry, the phase of the NMI separates altermagnets from $t\mathcal{T}$- and $\mathcal{PT}$-symmetric AFMs (Fig.~\ref{fig1}e-g), and its variation across reciprocal space carries the same sublattice-exchange sign as the nonrelativistic spin splitting (Fig.~\ref{fig1}h). Experimentally, we drive a single crystal to a single-domain population of 95-97\% with uniaxial pressure and field cooling, and combine two measurements. Spherical neutron polarimetry (SNP) determines the domain population and the complete complex NMI, which is purely real, as required for a centrosymmetric altermagnet (Fig.~\ref{fig2}). HPND at 125 Bragg reflections maps the projected NMI in three dimensions. Its nodal planes reproduce the four symmetry-enforced spin-degenerate planes of the $\alpha$-MnTe electronic bands (Fig.~\ref{fig3}). Calculations for CrSb, $\mathrm{MnF_2}$, $\alpha$-$\mathrm{Fe_2O_3}$, and $\mathrm{CuFeS_2}$ show that the NMI nodal planes contain the spin-degenerate planes of the bands across hexagonal, tetragonal, trigonal, and non-centrosymmetric lattices, in metals and insulators (Fig.~\ref{fig4}).

\section*{Results}\label{sec2}

\subsection*{Classification by Nuclear-Magnetic Interference}\label{subsec1}

In a compensated collinear magnet, the nuclear and magnetic structure factors at a reciprocal-lattice vector $\mathbf{G}=h\mathbf{a}^* + k\mathbf{b}^* + l\mathbf{c}^*$ (integer $h, k, l$) are 
\begin{equation}
    N(\mathbf{G}) = \sum_j b_j \, e^{-W_j} \, e^{i \mathbf{G}\cdot \mathbf{r}_j},
\label{eq:F_N}
\end{equation}
\begin{equation}
    M(\mathbf{G}) = p \sum_{s} m_{s} \, f_{s}({\mathbf{G}}) \, e^{-W_{s}} \, e^{i\mathbf{G}\cdot\mathbf{r}_s},
\label{eq:F_M}
\end{equation}
where $b_j$ is the coherent nuclear scattering length of atom $j$ at $\mathbf{r}_j$, $e^{-W}$ is the Debye-Waller factor, $p=\gamma r_0/2 = 2.695$~fm per $\mu_\mathrm{B}$, $f_{s}({\mathbf{G}})$ is the magnetic form factor, and $m_s=\pm m$ is the signed moment on magnetic site $\mathbf{r}_s$, directed along the unit vector $\hat{\mathbf{m}}$ (the N\'eel axis of a given domain). Neutrons couple only to the moment component perpendicular to $\mathbf{G}$, so the magnetic interaction vector is 
\begin{equation}
    \mathbf{M}_\perp(\mathbf{G})=M(\mathbf{G}) \, \mathbf{m}_\perp, \quad \quad
    \mathbf{m}_\perp = \hat{\mathbf{G}} \times (\hat{\mathbf{m}} \times \hat{\mathbf{G}}),
\label{eq:M_perp}
\end{equation}
with $\hat{\mathbf{G}}=\mathbf{G}/|\mathbf{G}|$. The real geometric vector $\mathbf{m}_\perp$ carries the dependence on the moment direction, and the complex scalar $M(\mathbf{G})$ carries the magnetic structure.
A shift of origin by $\mathbf{u}$ multiplies $N$ and $M$ by the same phase $e^{-i\mathbf{G}\cdot\mathbf{u}}$, so the scalar NMI, $NM^*$, is independent of origin and characterizes the relative phase between $N$ and $M$. Throughout, NMI denotes this scalar; the NMI map denotes $\mathrm{Re}(NM^*)$ over the reciprocal lattice; and the projected NMI denotes the orientation-weighted quantity measured by HPND.

Where $NM^*$ can lie in the complex plane is fixed by the symmetry relating the two sublattices. Let $\{ R|\bm{\tau} \}$ be an operation of the crystallographic space group, and let $\chi_\mathrm{R}=+1$ if it maps each magnetic sublattice onto itself and $\chi_\mathrm{R}=-1$ if it exchanges them. From Eqs.~(\ref{eq:F_N}) and (\ref{eq:F_M}), 
\begin{equation}
    N(R\mathbf{G}) = e^{iR\mathbf{G}\cdot \bm{\tau}} \, N(\mathbf{G)}, \quad \quad
    M(R\mathbf{G}) = \chi_\mathrm{R} \, e^{iR\mathbf{G} \cdot \bm{\tau}} \, M(\mathbf{G}).
\label{eq:transform}
\end{equation}
Because all weights in Eqs.~(\ref{eq:F_N}) and (\ref{eq:F_M}) are real, 
\begin{equation}
    N(-\mathbf{G}) = N^*(\mathbf{G}), \quad \quad
    M(-\mathbf{G}) = M^*(\mathbf{G}).
\label{eq:real}
\end{equation}

In a $t\mathcal{T}$-symmetric AFM, a translation $\mathbf{t}$ exchanges the two sublattices ($R\mathbf{G}=\mathbf{G}, \chi_\mathrm{R}=-1$). Because $2\mathbf{t}$ is a lattice translation $e^{2i\mathbf{G}\cdot\mathbf{t}}=1$, so either $e^{i\mathbf{G}\cdot\mathbf{t}}=1$, which forces $M=0$, or $e^{i\mathbf{G}\cdot\mathbf{t}}=-1$, which forces $N=0$. Nuclear and magnetic reflections never coincide and $NM^*=0$ everywhere. In a $\mathcal{PT}$-symmetric AFM such as $\mathrm{Cr_2O_3}$~\cite{brown2002determination}, inversion through the origin exchanges the sublattices ($R\mathbf{G}=-\mathbf{G},\chi_\mathrm{R}=-1$). Eq.~(\ref{eq:transform}) with $\bm{\tau}=0$ gives $N(-\mathbf{G})=N(\mathbf{G})$ and $M(-\mathbf{G})=-M(\mathbf{G})$, which together with Eq.~(\ref{eq:real}) make $N$ real and $M$ imaginary, so the NMI is purely imaginary. In a centrosymmetric altermagnet such as $\alpha$-MnTe, inversion preserves the sublattices ($R\mathbf{G}=-\mathbf{G},\chi_\mathrm{R}=+1$), so both $N$ and $M$ are real and the NMI is purely real. In non-centrosymmetric altermagnets, $NM^*$ generally has both real and imaginary parts. As summarized in Fig.~\ref{fig1}g, a nonzero $\mathrm{Re}(NM^*)$ at any reflection therefore excludes $t\mathcal{T}$- and $\mathcal{PT}$-symmetric AFMs. Because a compensated collinear magnet that lacks both symmetries is altermagnetic~\cite{vsmejkal2020crystal, vsmejkal2022beyond, vsmejkal2022emerging, liu2022spin, mazin2021prediction, song2025altermagnets, jungwirth2026symmetry}, a nonzero $\mathrm{Re}(NM^*)$ is a fingerprint of altermagnetism that does not rely on material-specific signatures.

\subsection*{Full Complex Interference Determined by Spherical Neutron Polarimetry}\label{subsec2}

\begin{figure}[h]
\centering
\includegraphics[width=0.5\textwidth]{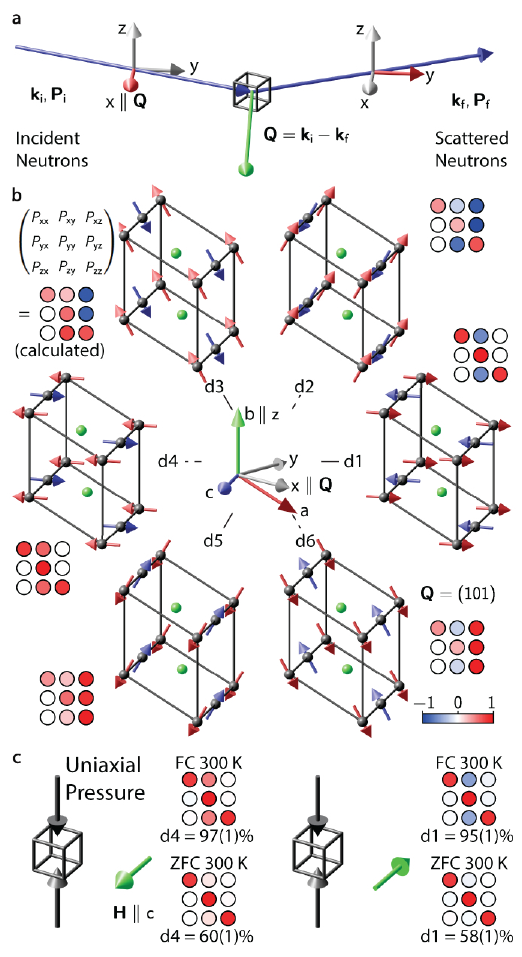}
\caption{\textbf{Spherical neutron polarimetry (SNP) resolves the interference and the domain population in $\alpha$-MnTe.} \textbf{a}, Scattering geometry and Blume-Maleev coordinates: $x\parallel\mathbf{G}$, where $\mathbf{G}=\mathbf{Q}=\mathbf{k_i} - \mathbf{k_f}$ at the Bragg condition; $y$ lies in the scattering plane and $z$ is vertical. \textbf{b}, The six magnetic domains with their calculated polarization matrices $\mathsf{P}$ at $\mathbf{G}=(101)$ in the $(h0l)$ scattering plane. \textbf{c}, Matrices measured at 300~K under uniaxial pressure along $[010]$. Left, after field cooling (FC) along $+c$ from 350~K and after zero-field cooling (ZFC) from 315~K. Right, the same for field cooling along $-c$. All elements are corrected for the flipping ratios.
}\label{fig2}
\end{figure}

SNP sets the incident polarization along any direction and analyzes any component of the scattered polarization~\cite{tasset1989zero, tasset1999spherical}. We use Blume-Maleev coordinates~\cite{blume1963polarization, maleev1963scattering, moon1969polarization}, with $x\parallel\mathbf{G}$, $z$ normal to the scattering plane and $y$ completing a right-handed set, and label polarization directions by $\alpha,\beta \in \{x,y,z\}$ with unit vectors $\hat{\mathbf{e}}_\alpha$ (Fig.~\ref{fig2}a). The measured polarization matrix $\mathsf{P}$ has elements 
\begin{equation}
    P_{\alpha\beta} = \frac{I_{\alpha\beta}^{++}-I_{\alpha\beta}^{+-}}{I_{\alpha\beta}^{++}+I_{\alpha\beta}^{+-}},
\label{eq:Pab}
\end{equation}
where $I_{\alpha\beta}^{+\pm}$ is the intensity for incident polarization along $+\hat{\mathbf{e}}_\alpha$ and scattered polarization analyzed parallel ($+$) or antiparallel ($-$) to $\hat{\mathbf{e}}_\beta$. For a fully polarized beam and ideal analysis~\cite{chatterji2005neutron, boothroyd2020principles},
\begin{equation}
    I_{\alpha\beta}^{+\pm} = |\langle \pm\beta | F | +\alpha \rangle|^2, \quad \quad
    F = N \mathbf{1} + \bm{\sigma} \cdot \mathbf{M}_\perp, 
\label{eq:Iab}
\end{equation}
where $\mathbf{1}$ is the $2\times2$ identity and $\bm{\sigma} = (\sigma_x,\sigma_y,\sigma_z)$ are the Pauli matrices. In general, the Blume-Maleev equations contain both chiral and NMI terms~\cite{blume1963polarization, maleev1963scattering, chatterji2005neutron, boothroyd2020principles}. For moments in the scattering plane, as for domains d1 and d4 at $\mathbf{G}=(101)$, $\mathbf{M}_\perp = M_y\hat{\mathbf{e}}_y$ with $M_y=Mm_{\perp,y}$, all chiral terms vanish, and
\begin{equation}
    \mathsf{P} = \frac{1}{|N|^{2} + |M_y|^{2}}
    \begin{pmatrix}
    |N|^{2} - |M_y|^{2}  & 2\mathrm{Re}(NM_y^*)    & -2\mathrm{Im}(NM_y^*)         \\
    0       & |N|^{2} + |M_y|^{2}    & 0         \\
    2\mathrm{Im}(NM_y^*)       & 2\mathrm{Re}(NM_y^*)  & |N|^{2} - |M_y|^{2}   \\   
    \end{pmatrix}.
\end{equation}
The diagonal elements fix the ratio $|M_y|/|N|$, the elements $P_{xy}$ and $P_{zy}$ fix $\mathrm{Re}(NM_y^*)$, and $P_{xz}$ and $P_{zx}$ fix $\mathrm{Im}(NM_y^*)$. Because $m_{\perp,y}$ is real, $\mathrm{Re}(NM_y^*) = m_{\perp,y}\,\mathrm{Re}(NM^*)$, and likewise for the imaginary part. One matrix therefore determines the complete complex NMI, magnitude and phase, at a given reflection. 

This readout requires a nearly single-domain crystal. In a mixture with fraction $\eta$ of one domain and $1-\eta$ of its time-reversed partner, the diagonal elements are unchanged, whereas all elements carrying the NMI are multiplied by $2\eta-1$. In a mixed-domain crystal  the interference and the domain population are thus entangled. As $\eta$ approaches 1, the measured matrix approaches the single-domain matrix, and SNP determines the population and the complex NMI from the same data.

Below the altermagnetic ordering temperature $T_\mathrm{AM}=307$~K, $\alpha$-MnTe orders with Mn moments aligned along $\mathbf{a}^*$, ferromagnetically within each $ab$ plane and antiparallel between adjacent planes~\cite{kriegner2016multiple, kriegner2017magnetic, liu2026strain}. The order transforms as the irreducible representation m$\Gamma_5^+$ of $P6_3/mmc$ and lowers the symmetry to the magnetic space group $Cm'c'm$ (No.~63.462; basis $(\mathbf b,-2\mathbf a-\mathbf b,\mathbf c;0,0,0)$)~\cite{liu2026strain}. This group contains inversion but neither $\mathcal{PT}$ nor any $t\mathcal{T}$ operation, and it permits a weak ferromagnetic moment along $c$. Because $Cm'c'm$ retains 8 of the 48 point operations of the gray group $P6_3/mmc1'$, there exist six magnetic domains (Fig.~\ref{fig2}b): three 120$^\circ$ orientational domains related by threefold rotation (d1, d3, and d5), and their time-reversed partners (d4, d6, and d2). Magnetic domains scatter incoherently, and $NM^*$ changes sign between time-reversed partners, so the interference averages to zero in a balanced sample~\cite{mcclarty2025observing, liu2026observation}.

In $\alpha$-MnTe, compressive uniaxial pressure along the nearest-neighbor Mn-Mn bond direction selects one pair of time-reversed domains~\cite{liu2026strain}, and field cooling, which couples to the weak ferromagnetic moment, selects one member of each time-reversed pair~\cite{amin2024nanoscale,liu2026observation,pan2026magnetic}. We applied uniaxial pressure along $[010]$, normal to the $(h0l)$ scattering plane that contains the moments of d1 and d4, and cooled the crystal from 350~K to 300~K in a 0.4~T field along $c$. The field-cooled crystal was then transferred, still under pressure, to the zero-field chamber on the HB-1 spectrometer.

As shown in Fig.~\ref{fig2}c, after field cooling along $+c$, the flipping-ratio-corrected matrix at $\mathbf{G}=(101)$ shows large, positive $P_{xy}=0.499(6)$ and $P_{zy}=0.493(6)$, whereas $P_{xz}$ and $P_{zx}$ remain small 0.023(7) and -0.013(6) (Table~\ref{tab1}). Comparison with the calculated single-domain matrices gives a d4 population of 97(1)\%. Field cooling along $-c$ reverses the sign of $P_{xy}$ and $P_{zy}$ and gives 95(1)\% d1. The interference thus reverses with the domain, as expected for $NM^*\propto m$. Zero-field cooling from 315~K under the same uniaxial pressure leaves a partial imbalance, 60(1)\% d4 and 58(1)\% d1 in the two sequences. A partially imbalanced crystal shows the interference but does not, on its own, fix its size. In the field-cooled state the near-vanishing of $P_{xz}$ and $P_{zx}$ bounds $|\mathrm{Im}(NM^*)/\mathrm{Re}(NM^*)| \lesssim 0.05$ at $(101)$. The complete complex NMI of $\alpha$-MnTe is therefore purely real within experimental accuracy, as required for a centrosymmetric altermagnet and excluded for $t\mathcal{T}$- and $\mathcal{PT}$-symmetric AFMs.

\subsection*{Altermagnetic Symmetry Revealed by a Projected Interference Map}\label{subsec3}

\begin{figure}[h]
\centering
\includegraphics[width=0.5\textwidth]{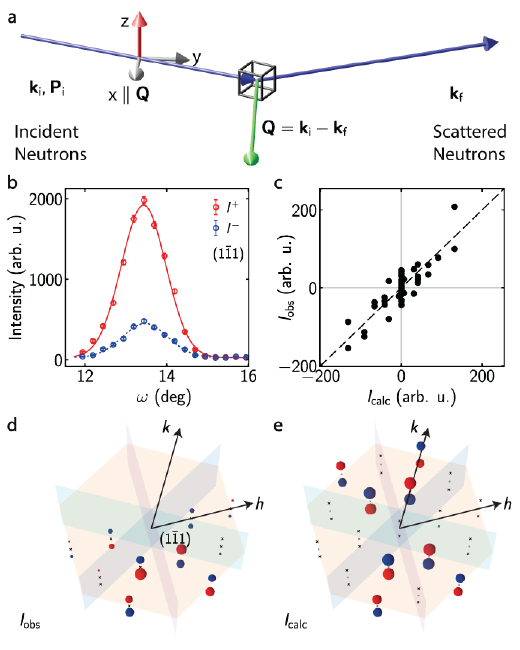}
\caption{\textbf{Half-polarized neutron diffraction (HPND) maps the projected interference in $\alpha$-MnTe.} \textbf{a},  Scattering geometry: incident polarization $\pm\hat{\mathbf{e}}_z$, with no analysis of the scattered beam. \textbf{b}, Rocking scans at $\mathbf{G}=(1\bar{1}1)$ for incident spin parallel and antiparallel to $\hat{\mathbf{e}}_z$, from the d1-dominated sample at 5~K. Error bars indicate one standard deviation. \textbf{c}, Measured ($I_\mathrm{obs}=I_z^{+} - I_z^{-}$) versus calculated ($I_\mathrm{calc}=4\,(\hat{\mathbf{e}}_z\cdot\mathbf{m}_\perp) \, \mathrm{Re}(NM^*)$) intensity difference for all measured reflections at 5~K. Error bars are smaller than the symbols. \textbf{d,e}, Observed and calculated projected NMI maps at 5~K in the low-$l$ region. Sphere size is proportional to the square root of magnitude and color indicates the sign. Measured magnitudes below 2\% of the maximal value are cut off. Shaded planes are the symmetry-enforced nodal planes of $\alpha$-MnTe.
}\label{fig3}
\end{figure}

SNP measures one reflection at a time, whereas HPND trades full polarization analysis for efficiency (Fig.~\ref{fig3}a): the incident polarization is reversed between $+\hat{\mathbf{e}}_\alpha$ and $-\hat{\mathbf{e}}_\alpha$ and the scattered intensity is recorded without analysis~\cite{mcclarty2025observing, liu2026observation, faure2026altermagnetism}. Because $\mathbf{M}_\perp \perp \mathbf{G}$, the interference contributes only for $\alpha=y$ or $z$. For a single domain of a compensated collinear magnet, chiral terms vanish and
\begin{equation}
    I_\alpha^{\pm} = |N|^2 + |M_\perp|^2 \pm 2 \, (\hat{\mathbf{e}}_\alpha\cdot\mathbf{m}_\perp) \, \mathrm{Re}(NM^*).
\label{eq:Ipm}
\end{equation}
The flipping difference isolates the projected NMI:
\begin{equation}
    I_\alpha^{+} - I_\alpha^{-} = 4 \, (\hat{\mathbf{e}}_\alpha\cdot\mathbf{m}_\perp) \, \mathrm{Re}(NM^*).
\label{eq:Ip-Im}
\end{equation}
The projection factor $\hat{\mathbf{e}}_\alpha\cdot\mathbf{m}_\perp$ depends on the domain and on the measurement geometry, and $\mathrm{Im}(NM^*)$ is inaccessible. The two measurements are therefore complementary: SNP supplies the domain population and the phase at selected reflections, and HPND supplies the projected NMI throughout reciprocal space.

We mounted the same crystal, prepared in the d1-dominated state (field cooling along $-c$), on a four-circle diffractometer with the polarization along the vertical axis $\hat{\mathbf{e}}_z$, and collected rocking scans at 125 reflections at 5~K. Even-$l$ reflections show identical intensities for the two incident spin states, whereas many odd-$l$ reflections show a clear difference, as in the rocking scans at $\mathbf{G}=(1\bar{1}1)$ (Fig.~\ref{fig3}b). This partition follows from the NiAs structure. The two Mn sites, at $z=0$ and $1/2$, are separated by $c/2$ and therefore scatter with relative phase $e^{i\pi l}=(-1)^l$. The antiparallel Mn moments thus add in $M \propto 1-e^{i\pi l}$ only for odd $l$, whereas the Mn nuclear amplitude, $\propto 1+e^{i\pi l}$, and any uniform magnetization, including the weak ferromagnetic moment, contribute only for even $l$. The identical even-$l$ intensities therefore also show that the net magnetization produces no detectable interference. At odd $l$, the NMI is the product of Te nuclear and Mn magnetic scattering, and Eqs.~(\ref{eq:F_N}) and (\ref{eq:F_M}) give, for domain d1, 
\begin{equation}
    \mathrm{Re}(NM^*) \propto (-1)^{(l+1)/2} \, \sin \Big[ \frac{2\pi}{3}(h+2k) \Big],\quad \quad l \ \mathrm{odd},
\label{eq:NMI_MnTe}
\end{equation}
which generates the NMI map shown in Fig.~\ref{fig1}h.

The reflection $(101)$, at which SNP established a purely real NMI, shows a much smaller difference than the symmetry-related reflections $(1\bar{1}1)$ and $(011)$. For d1 the moment lies in the $(h0l)$ plane, so $\hat{\mathbf{e}}_z \cdot \mathbf{m}_\perp$ nearly vanishes at $(101)$ in this geometry. Once the projection factor is included, the measured $I_z^{+} - I_z^{-}$ agrees with the calculation $4 \, (\hat{\mathbf{e}}_z\cdot\mathbf{m}_\perp) \, \mathrm{Re}(NM^*)$ (Fig.~\ref{fig3}c). Figs.~\ref{fig3}d,e show the observed and calculated projected NMI maps in the low-$l$ region. Both maps show nodes on the basal plane $l=0$ and on the three vertical planes $h=k$, $h=-2k$, and $k=-2h$, which contain $\mathbf{c}^*$ and pass through the K points of the Brillouin zone. The projection factor  changes sign across some planes in this geometry, but the nodal planes of the measured projected map are those of $\mathrm{Re}(NM^*)$ itself and display the altermagnetic symmetry directly.

\subsection*{Symmetry Origin of the Node Correspondence between Interference and Bands}\label{subsec4}

The NMI map is constrained by symmetry. Combining Eqs.~(\ref{eq:transform}) and (\ref{eq:real}) gives, for any crystal operation $\{ R|\bm{\tau} \}$, 
\begin{align}
    N(R\mathbf{G}) M^*(R\mathbf{G}) = \chi_\mathrm{R}\, N(\mathbf{G})M^*(\mathbf{G}), \quad\quad
    \mathrm{Re}\big[  N(-\mathbf{G}) M^*(-\mathbf{G}) \big] = \mathrm{Re}\big[  N(\mathbf{G}) M^*(\mathbf{G}) \big].
\label{eq:NMI_symm}
\end{align}
The translation phases cancel in the product, so screws and glides act through their point parts. If a sublattice-exchanging operation leaves $\mathbf{G}$ invariant ($R\mathbf{G}=\mathbf{G}$), Eq.~(\ref{eq:NMI_symm}) gives $NM^*=-NM^*$, and the interference vanishes. If it reverses $\mathbf{G}$ ($R\mathbf{G}=-\mathbf{G}$), $\mathrm{Re}(NM^*)$ must be both odd and even at $\mathrm{G}$, and again vanishes. A sublattice-exchanging mirror or glide therefore forces $\mathrm{Re}(NM^*)=0$ on the reciprocal-space plane it fixes, as does a sublattice-exchanging twofold rotation or screw on the plane perpendicular to its axis. These constraints depend only on the space group, not on scattering lengths, form factors, or atomic coordinates. 

In $\alpha$-MnTe, the sublattice-exchanging operations ($\chi_\mathrm{R}=-1$) are the twelve operations of $P6_3/mmc$ each carrying a $c/2$ translation. The mirror at $z=1/4$ fixes the $l=0$ plane, and the three $c$-glides fix the vertical planes $h=k$, $h=-2k$, and $k=-2h$. Because inversion preserves the sublattices, each twofold rotation or screw shares the $\chi_\mathrm{R}$ of the mirror or glide normal to its axis and adds no other nodal planes. The NMI map therefore has exactly four symmetry-enforced nodal planes through the origin. Its additional zeros at even $l$ or at $h\equiv k$ (mod 3), and the sign alternation between odd-$l$ layers in Eq.~(\ref{eq:NMI_MnTe}), arise instead from the Mn and Te site positions and have no counterpart in the band structure. Because the electronic bands are periodic in reciprocal space, only planes through the origin are compared below.

The same operations constrain the electronic bands in the absence of spin-orbit coupling. With spin quantized along the N\'eel axis, a sublattice-preserving operation maps each spin channel onto itself, whereas a sublattice-exchanging one maps spin-up onto spin-down bands. The spin splitting $\Delta E_n(\mathbf{k})=E_n^\uparrow(\mathbf{k}) - E_n^\downarrow(\mathbf{k})$ of consistently paired bands therefore satisfies
\begin{equation}
    \Delta E_n (R\mathbf{k}) = \chi_\mathrm{R} \Delta E_n(\mathbf{k}), \quad \quad
    \Delta E_n(-\mathbf{k}) = \Delta E_n(\mathbf{k}),
\label{eq:band_symm}
\end{equation}
where the second relation follows from time reversal combined with a spin rotation, a symmetry of any collinear magnet without spin-orbit coupling~\cite{vsmejkal2020crystal, vsmejkal2022beyond, vsmejkal2022emerging, liu2022spin, mazin2021prediction, song2025altermagnets, jungwirth2026symmetry}. At band crossings, these relations apply to the spin-resolved bands without reference to a particular band index. Eqs.~(\ref{eq:NMI_symm}) and (\ref{eq:band_symm}) carry the same sign $\chi_\mathrm{R}$. Every operation that forces the NMI to vanish on a plane through the origin therefore enforces spin degeneracy on the corresponding plane in momentum space. For $\alpha$-MnTe, these are the basal plane and the three vertical planes through K. The calculated bands are spin degenerate on these planes and split away from them, as along $\Gamma$-$L$ (Figs.~\ref{fig1}c,d).

\subsection*{Node Correspondence Examined across Altermagnets}\label{subsec5}

The argument uses only the space group and the sublattice assignment, so it is not specific to $\alpha$-MnTe. We calculate $\mathrm{Re}(NM^*)$ at Bragg reflections for four further altermagnets, CrSb, MnF$_2$, $\alpha$-Fe$_2$O$_3$, and CuFeS$_2$, and compare it with nonrelativistic density functional theory (DFT) band structures. The set spans hexagonal (CrSb), tetragonal (MnF$_2$), trigonal ($\alpha$-Fe$_2$O$_3$), and non-centrosymmetric tetragonal (CuFeS$_2$) lattices, in metals and insulators.

\begin{figure}[h]
\centering
\includegraphics[width=1\textwidth]{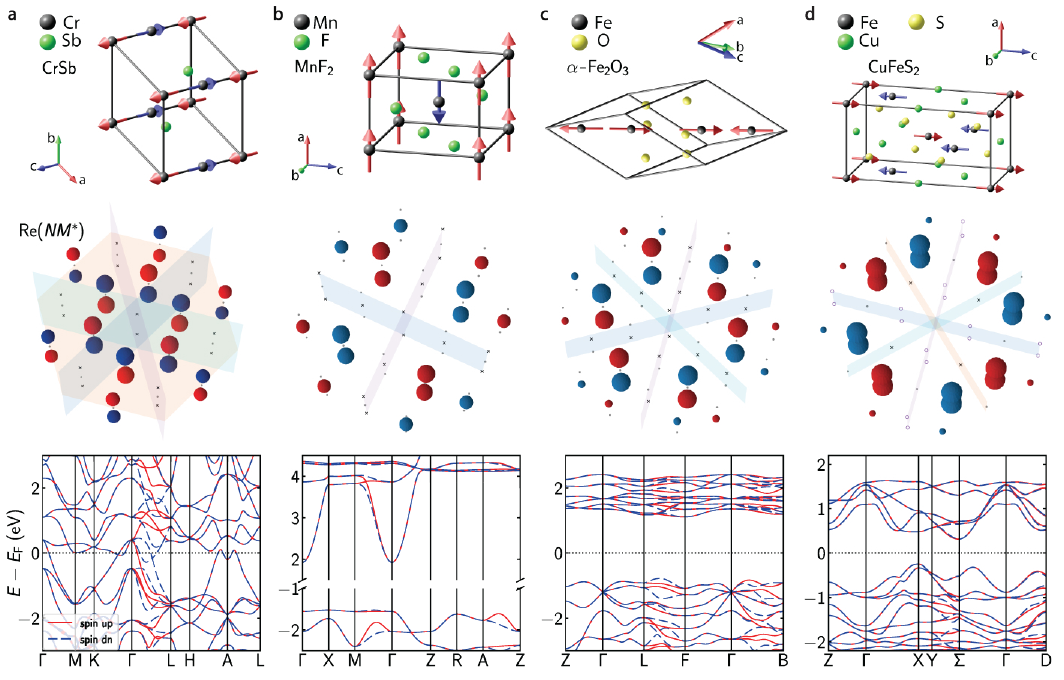}
\caption{\textbf{Interference and band splitting share symmetry constraints across altermagnets.} \textbf{a-d}, Magnetic structures (top), calculated NMI maps $\mathrm{Re}(NM^*)$ (middle) and band structures calculated without spin-orbit coupling (bottom) for CrSb (\textbf{a}), MnF$_2$ (\textbf{b}), $\alpha$-Fe$_2$O$_3$ (\textbf{c}), and CuFeS$_2$ (\textbf{d}). Sphere size is proportional to the square root of magnitude and color indicates the sign. Shaded planes are the symmetry-enforced nodal planes. Electronic bands are spin degenerate on these planes and split away from them. 
}\label{fig4}
\end{figure}

CrSb has the NiAs structure of $\alpha$-MnTe, but its moments point along $c$ (Fig.~\ref{fig4}a). Its NMI map has the sign pattern of that of $\alpha$-MnTe with $b_\mathrm{Sb}$ in place of $b_\mathrm{Te}$ and the Cr form factor and moment in place of those of Mn. Reorienting the moments changes only the projection factor, which is not included in Fig.~\ref{fig4}. This is the neutron diffraction counterpart of the statement that, without spin-orbit coupling, the symmetry of the band splitting does not depend on the moment direction. 

In the insulating rutile $\mathrm{MnF_2}$, the Mn sublattices at $(000)$ and $(\frac{1}{2}\frac{1}{2}\frac{1}{2})$ are exchanged by the $4_2$ screw axis and by the $n$-glides perpendicular to $a$ or $b$ (Fig.~\ref{fig4}b). For $h+k+l$ odd, 
\begin{equation}
    \mathrm{Re}(NM^*) \propto \sin(2\pi xh) \sin(2\pi xk),
\end{equation}
where $x$ is the F positional parameter. The NMI vanishes and changes sign across the planes $h=0$ and $k=0$, the planes on which the calculated band splitting vanishes. 

$\alpha$-$\mathrm{Fe_2O_3}$ below the Morin transition, with moments along $c$, shows that the correspondence holds in one direction only (Fig.~\ref{fig4}c). Its NMI map changes sign across three vertical planes on which $\Delta E$ vanishes, but it also vanishes and changes sign across $l=0$, where $\Delta E$ does not. No operation of $R\bar{3}c$ fixes this plane. The zero arises because the Fe positions are invariant under a $c/2$ translation combined with spin reversal, so $M$ vanishes at every even $l$. The nodes of $\mathrm{Re}(NM^*)$ therefore include every symmetry-enforced node of the nonrelativistic splitting, whereas the converse holds only for planes fixed by a sublattice-exchanging operation of the space group. 

CuFeS$_2$ lacks inversion symmetry, so Eqs.~(\ref{eq:transform}) and (\ref{eq:real}) no longer force $NM^*$ to be real (Fig.~\ref{fig4}d). It acquires an imaginary part that is odd under $\mathbf{G}\rightarrow-\mathbf{G}$ and has no counterpart in $\Delta E$, which is even in $\mathbf{k}$. The real part retains both properties in Eq.~(\ref{eq:NMI_symm}) and reproduces the nodal structure of $\Delta E$. In non-centrosymmetric altermagnets, HPND, which senses only $\mathrm{Re}(NM^*)$ through Eq.~(\ref{eq:Ip-Im}), and SNP, which resolves both real and imaginary components, therefore carry complementary information.

\section*{Discussion}

The NMI obeys the same sublattice-exchange symmetry as the spin splitting of the bands in an altermagnet. Its phase therefore identifies altermagnetic order, and its nodal planes in reciprocal space contain the symmetry-enforced spin-degenerate planes of the bands. The interference $NM^*$ classifies compensated collinear magnets: it vanishes in $t\mathcal{T}$-symmetric AFMs, is purely imaginary in $\mathcal{PT}$-symmetric ones, and acquires a real part only in altermagnets. On $\alpha$-MnTe, a nearly single-domain crystal turns this principle into a measurement standard. SNP fixes the domain population and the complete complex NMI at selected reflections, and HPND maps the projected NMI in three dimensions and reveals the altermagnetic symmetry. While the SNP data were corrected for the flipping ratios, the HPND data are uncorrected, so the shared nodal planes are evident directly in the raw data from a nearly single-domain sample. The nuclear amplitude thus serves as a phase reference that turns a real-space magnetic structure into a map of the symmetry organizing the electronic states in momentum space.

For both SNP and HPND, the calculated observables were obtained from Eqs.~(\ref{eq:F_N})-(\ref{eq:Ip-Im}) using input values taken from the National Institute of Standards and Technology (NIST) Center for Neutron Research website~\cite{sears1992neutron}, and were cross-checked with Mag2Pol software~\cite{qureshi2019mag2pol}. The protocol of domain engineering, SNP and HPND mapping applies to compensated collinear magnets, metallic or insulating, and requires no clean surface. It can therefore address candidates whose magnetic state remains debated, and insulating altermagnets that are inaccessible to photoemission spectroscopy. Combined with strain and field control of domains, the same measurement could follow how the symmetry of the spin splitting evolves across transitions between altermagnetic and conventional orders.

\section*{Methods}

\subsection*{Sample Synthesis and Characterization}

Centimeter-size high-quality single crystals of $\alpha$-MnTe were grown by a flux method. The crystal used here comes from the same batch as that of a previous study~\cite{liu2026strain}, which reports the growth, phase purity (powder X-ray diffraction with Rietveld refinement), chemical composition and physical properties. No noticeable differences were found across the samples from the batch, so these characterizations are not repeated here.

\subsection*{Domain Engineering}

The crystal orientation of a high-quality sample was determined by X-ray Laue diffraction in a back-scattering geometry at Rice University, after which the sample was cut by a wire saw and manually polished into a cuboid ($2\times4\times5$~mm$^3$) with one pair of faces normal to $[010]$, i.e. parallel to the $(h0l)$ plane spanned by $\mathbf{a}^*$ and $\mathbf{c}^*$. Alignment on the CG-1B diffractometer at Oak Ridge National Laboratory (ORNL) showed a misorientation of less than $0.5^\circ$ in all directions. The sample was mounted in a clamp cell from which a uniaxial pressure was applied along the $[010]$ direction. Before installation on the instruments, the assembly was placed in a permanent-magnet assembly providing a 0.4~T field along $c$ (measured with a a gauss meter), heated with a heat gun to above 350~K, and colled to 300~K in the field.

\subsection*{Spherical Neutron Polarimetry (SNP)}
SNP measurements were performed using PHiTPAD~\cite{silva2025development} on the HB-1 polarized triple-axis spectrometer (PTAX) at the High Flux Isotope Reactor (HFIR), ORNL. The domain-engineered $\alpha$-MnTe crystal in the clamp cell was mounted in the $(h0l)$ scattering plane, and neutrons of 13.5~meV (2.46~\AA) were used. Polarization components refer to the Blume-Maleev coordinates defined in the main text. All matrix elements were corrected for the flipping ratios.

\subsection*{Half-Polarized Neutron Diffraction (HPND)}
HPND was carried out using the same sample on the HB-3A diffractometer (DEMAND)~\cite{chakoumakos2011four,cao2018demand} at HFIR (ORNL). Neutrons of 1.533~$\AA$ wavelength were selected by a Si(220) monochromator, and the polarization was aligned parallel or antiparallel to the vertical axis by the S-bender supermirror with a guide field. The beam polarization, calibrated with a Heusler crystal before the sample was loaded, was 95\%. The domain-engineered $\alpha$-MnTe crystal was mounted on the four-circle goniometer, allowing Bragg reflections throughout three-dimensional reciprocal space to be accessed. Rocking scans were collected at 5~K for both incident spin states.

\subsection*{Density Functional Theory (DFT)}
Electronic band structures of $\alpha$-MnTe, CrSb, $\alpha$-Fe$_2$O$_3$, MnF$_2$, and CuFeS$_2$ were calculated using spin-polarized DFT as implemented in Quantum ESPRESSO 7.4.1~\cite{giannozzi2009quantum}. Exchange and correlation were treated using the Perdew-Burke-Ernzerhof generalized gradient approximation~\cite{perdew1996generalized} with projector augmented-wave pseudopotentials~\cite{dal2014pseudopotentials}. Compensated collinear configurations were initialized on the corresponding sublattices. An effective Hubbard interaction ($U=4$~eV) was applied to the Mn $3d$ states in $\alpha$-MnTe and MnF$_2$ and the Fe $3d$ states in $\alpha$-Fe$_2$O$_3$~\cite{dudarev1998electron}, while no Hubbard correction was applied to CrSb or to the Cu sites in CuFeS$_2$. Spin-orbit coupling was omitted throughout to isolate the nonrelativistic spin dependence of the electronic structure. Self-consistent charge and spin densities were obtained using material-specific $k$-point meshes and plane-wave cutoffs, followed by band calculations along reciprocal-space paths defined in the cells.

\section*{Acknowledgements}

We thank Xudan Zhang, Yiqing Hao, Lei Chen, and Chong Wang for discussions. Material synthesize at Rice and neutron scattering experiments were supported by the U.S. DOE, BES under Grant No. DE-SC0026179 (P.D., Q.S.). The characterization and theory work at Rice was supported by Robert A. Welch Foundation under Grant Nos. C-1839 (P.D.) and C-1411 (Q.S.), respectively. 
The theory work at HKUST was supported by the Hong Kong Research Grants Council (CRS$\_$HKUST603/25, C6046-24G, 16306722, 16304523, 16311125, and AoE/P-604/25-R).
The SNP work was supported by the U.S. DOE, BES, early career research program award KC0402010, under Contract DE-AC05-00OR22725.
The research used resources at the High Flux Isotope Reactor, a DOE Office of Science User Facility operated by Oak Ridge National Laboratory. The beam time was allocated to HB-1 (PTAX) and HB-3A (DEMAND) on proposal numbers IPTS-38429.1 and IPTS-37206.1, respectively. 
The research was supported in part by an appointment to the ORNL GRO Program, sponsored by the U.S. DOE and administered by the Oak Ridge Institute for Science and Education.

\section*{Author Contributions}

J.L., P.D., and T.C. conceived the project. The sample assembly was prepared by S.X. Polarized neutron diffraction measurements were performed and analyzed by S.X., Z.W., T.Z., and T.C. with support from M.M., C.J., and Y.W. DFT calculations were performed by T.C. S.X., X.F., J.L., P.D., and T.C. prepared the manuscript with input from Y.F., N.Q., H.W., and Q.S. All authors contributed to reviewing the manuscript.

\section*{Competing Interests}
The authors declare no competing interests.\\

\section*{Tables}

\begin{table}[htbp]
\centering
\caption{\textbf{Polarization matrix of domain-engineered $\alpha$-MnTe at $\mathbf{G}=(101)$ and 300~K.} Measured after field cooling along $+c$ (FC) from 350~K and after subsequent zero-field cooling (ZFC) from 315~K, compared with the calculated single-domain values for d1 and d4. All elements are corrected for the flipping ratios.
}\label{tab1}
\begin{tabular}{@{}lccc@{}}
\toprule
         & FC        & ZFC       & d1/d4      \\
\midrule
$P_{xx}$ & 0.789(5)  & 0.787(4)  & 0.849      \\
$P_{xy}$ & 0.499(6)  & 0.091(6)  & $\mp$0.528 \\
$P_{xz}$ & 0.023(7)  & 0.010(6)  & 0.000      \\
$P_{yx}$ & $-0.025(7)$ & $-0.011(7)$ & 0.000    \\
$P_{yy}$ & 1.001(3)  & 0.946(3)  & 1.000      \\
$P_{yz}$ & 0.022(6)  & 0.027(7)  & 0.000      \\
$P_{zx}$ & $-0.013(6)$ & 0.001(6)  & 0.000      \\
$P_{zy}$ & 0.493(6)  & 0.119(6)  & $\mp$0.528 \\
$P_{zz}$ & 0.843(5)  & 0.868(4)  & 0.849      \\
\bottomrule
\end{tabular}
\par\smallskip
{\footnotesize Matrix elements of d1/d4 are calculated with an ordered moment of $1.47\,\mu_\mathrm{B}$ per Mn, appropriate to 300~K.}
\label{table:SNP}
\end{table}

\section*{Figures}

\end{document}